\pdfoutput=1
\documentclass[sigconf, nonacm, 10pt]{acmart}

\usepackage{xcolor}
\usepackage{xurl}
\usepackage{algorithm}
\usepackage{algorithmicx}
\usepackage[noend]{algpseudocode}
\usepackage{enumitem}
\setlist{noitemsep,topsep=0pt,parsep=0pt,partopsep=0pt}
\usepackage[english]{babel}
\usepackage[font=small,skip=5pt]{caption}
\usepackage{amsmath}
\usepackage{xspace}
\usepackage{flafter}
\usepackage{graphicx}
\usepackage{pifont}
\usepackage[libertine]{newtxmath}
\usepackage{colortbl}
\usepackage{tabularx}
\usepackage{tikz}

\definecolor{tacao}{RGB}{234, 182, 118}
\definecolor{hmarkamber}{HTML}{E08A00}

\DeclareRobustCommand{\cmark}{\textcolor[HTML]{1A7F37}{\ding{52}}}
\DeclareRobustCommand{\xmark}{\textcolor[HTML]{C1121F}{\ding{56}}}
\DeclareRobustCommand{\hmark}{%
  \tikz[baseline=-0.52ex]{%
    \fill[hmarkamber] (0,0) ++(90:0.66ex) arc (90:270:0.66ex) -- cycle;
    \draw[hmarkamber, line width=0.17ex] (0,0) circle (0.66ex);
  }%
}
\newcommand{\thdr}[2]{\textcolor{white}{\textbf{\shortstack[c]{\rule{0pt}{2.2ex}#1\\[1pt]#2\rule[-0.8ex]{0pt}{0pt}}}}}

\def\fig{Fig.\xspace}
\def\tab{Tab.\xspace}
\def\alg{Alg.\xspace}

\def\ie{{\textit{i.e.}\xspace}}
\def\eg{{\textit{e.g.}\xspace}}
\def\etc{{\textit{etc.}\xspace}}
\def\vs{{\textit{vs.}\xspace}}

\DeclareMathOperator*{\argmin}{arg\,min}
\DeclareMathOperator*{\argmax}{arg\,max}

\newcommand{\head}[1]{{\noindent \textbf{#1:}}}

\newcommand{\vr}[1]{\textit{#1}}
\newcommand{\lcom}[1]{\textcolor{black!55}{\textit{//\,#1}}}
\newcommand{\passq}[2]{\textcolor{#1}{\textit{//\,#2}}}
\algrenewcommand{\algorithmiccomment}[1]{\;\textcolor{black!55}{\textit{//\,#1}}}

\graphicspath{{./pdf/}}
\DeclareGraphicsExtensions{.pdf,.jpeg,.png}

\usepackage{vigil-listings}

\def\sysname{\textsc{Vigil}\xspace}

\begin{document}

\title[\sysname]{\sysname: Automating Symbolic Verification for Mobile GUI Agents}
\author[Luca Jiang-Tao Yu et al.]{%
  Luca Jiang-Tao Yu\textsuperscript{1},
  Daqian Ding\textsuperscript{1},
  Zhixiong Niu\textsuperscript{2},
  Yiming Qiu\textsuperscript{1},
  Chenshu Wu\textsuperscript{1}}
\affiliation{%
  \institution{\textsuperscript{1}The University of Hong Kong, Hong Kong SAR}
  \country{}
  \institution{\textsuperscript{2}Microsoft Research, China}
  \country{}
}

\renewcommand{\shortauthors}{\sysname}

\begin{abstract}
Mobile GUI agents act directly on personal devices, yet their actions from probabilistic inference remain unbounded with no guarantee before execution.
Existing mitigation techniques are limited: Symbolic verifiers are deterministic yet demand prohibitive manual effort, while neural verifiers are automatic but lack runtime guarantees.
We propose \sysname, an automated symbolic verifier that ensures both automation and determinism.
Offline, \sysname explores an app, lifts its recorded traces into an extended finite-state machine (EFSM), and admits neural semantic guardrails only after grounding each one back to recorded evidence and compiling them into executable clauses.
Online, the symbolic EFSM model guides the agent plan, shields each proposed action and resulting state independently without any runtime neural inference, and returns each refusal as structured evidence for re-planning and unresolved gaps as new observations for continuous evolution.
Across four controlled apps and 20 unmodified real-world apps, \sysname raises benign task success by over 12 percentage points, and non-benign task success by over 30 percentage points, at a latency overhead of 3.3 ms per symbolic action check.
\end{abstract}
\maketitle

\section{Introduction}
\label{sec:introduction}
\begin{figure}
    \centering

    \includegraphics[width=1\linewidth]{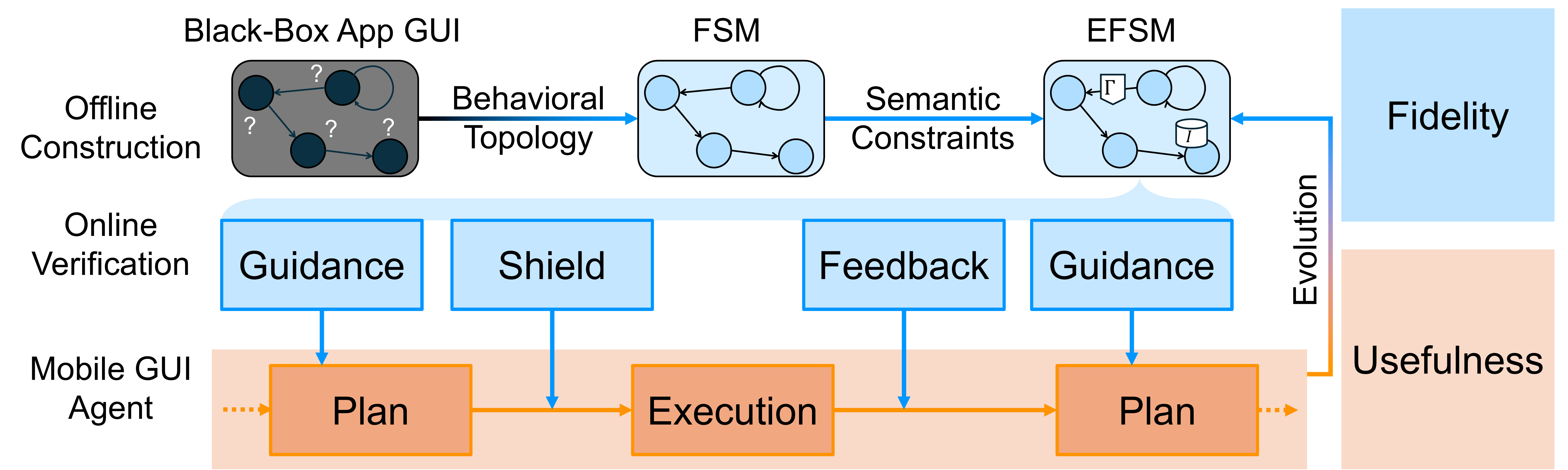}
    \caption{Design requirements and overview.}
    \label{fig:design_requirements}
\end{figure}

Large language models (LLMs) are evolving from request-level chatbots into agents that carry out concrete real-world tasks \cite{zhang2025aflow}.
Among the proliferating agents \cite{dang2026multi,ro2025sherlock} on mobile devices \cite{zhang2025mobiagent,tian2026agentprog}, mobile GUI agents are particularly useful since they operate through the same interface used by human users, which is often the only channel readily and uniformly accessible without dedicated developer support.
By mapping natural language requests to taps, text input, and swipes, these agents can navigate mobile applications, fill forms, send messages, and complete multi-step workflows \cite{rawles2025androidworld,xing2024understanding,chen2024spa}.
Despite their potential, mobile GUI agents face a fundamental reliability challenge:
Their actions are generated through probabilistic inference rather than derived from an explicit specification, rendering no correctness guarantee for any individual action \cite{zhang2024fusion}.
While the task-level accuracy improves as LLMs evolve, it does not provide action-level assurance \cite{dai2026v}.
Once executed, an incorrect GUI action may irreversibly send private content, transfer money, or change a security setting \cite{lee2026mobilesafetybench,feng2026agenthazard}.

To close this gap,
the community has proposed many preflight validation techniques, which largely fall into two categories.
On one hand, \textit{neural verifiers} either ask another LLM model to review each proposed action \cite{wanyan2026look,wu2026oracle,zhang2026don}, or train a dedicated verifier model to predict action-level verdicts \cite{dai2026v,wang2026gaia}.
These neural approaches achieve \textit{automation} at the cost of \textit{determinism}, as their final decisions remain under probabilistic neural authority and therefore do not provide deterministic enforcement independent of learned reasoning.
\textit{Symbolic verifiers}, on the other hand, check agent-proposed actions against symbolic rules before execution, thereby enforcing determinism \cite{wang2025agentspec,shi2025progent,xiang2024guardagent,miculicich2025veriguard,lee2025verisafe}.
However, they rely on human experts to construct, integrate, and maintain per-app specifications, limiting their automation and coverage to what is manually specified.
Existing approaches therefore offer either automated but probabilistic verdicts or deterministic but manually maintained enforcement, not both.
In this work, we investigate the viability of a mobile GUI agent verifier that provides \textit{both} automated construction and deterministic enforcement.
In particular, we study whether the manual efforts involved in building symbolic verifiers can be automated.
We start by modeling each mobile app as an \textit{extended finite-state machine (EFSM)},
where each screen maps to a state, each action corresponds to a transition between states, and an action succeeds only when it meets all guardrail conditions tied to the transition.
Through the lens of an EFSM,
a mobile GUI agent verifier must simultaneously satisfy the following requirements, as illustrated in \fig \ref{fig:design_requirements}:
\begin{itemize}[noitemsep, topsep=0pt, leftmargin=*, label=$\diamond$]
    \item \textbf{Fidelity.}
    The verifier must maintain an executable EFSM that faithfully captures both the behavioral topology and semantic constraints of a black-box app GUI.
    Since no finite exploration can foresee every interaction, this fidelity must persist after the initial build: the verifier must continuously refine the EFSM as new evidence emerges.
    \item \textbf{Usefulness.}
    A faithful EFSM model is useful only if its knowledge can effectively govern agent behavior.
    The verifier must therefore turn the EFSM into actionable guidance and shield---helping the agent reason about valid behavior, preventing invalid actions and states from causing damage, and translating failures into structured evidence that enables subsequent re-planning.
\end{itemize}

These requirements create a fundamental tension.
High-fidelity modeling requires understanding application semantics that are difficult to acquire through symbolic procedures alone, while effective verification requires explicit rules and deterministic, independently checkable verdicts.
Our key insight is to use LLMs for \textit{interpretation}, but not for \textit{verification}.
Neural reasoning helps recover the semantics needed to build and extend the symbolic EFSM model, whereas symbolic procedures determine what knowledge is accepted into the EFSM and how that knowledge is enforced in the agent workflow.
In this paper, we design \sysname, an \textit{automated symbolic verifier} built on top of this separation principle:

\head{$\blacksquare$ Offline Construction}
To automate EFSM construction, \sysname explores an application offline and organizes the observed GUI states and canonical actions into an evidence-grounded graph.
An LLM interprets the recorded screens and proposes semantic guardrails around observed properties.
The LLM-proposed guardrails are treated only as promising candidates rather than the ground truth.
A symbolic admission procedure then grounds each candidate back into recorded GUI elements, checks for inconsistencies or conflicts, and compiles accepted candidates into rules for the symbolic verifier.
At runtime, each rule is evaluated by the symbolic verifier without neural inference, decoupling neural semantic proposal from symbolic verification.

\head{$\blacksquare$ Online Verification}
To automate agent workflow integration,
\sysname functions across all phases of an agent's plan--execution loop.
During planning, \sysname provides \textit{guidance} that helps the agent situate its current state, enumerate available actions, and understand the relevant guardrails. During execution, \sysname serves as a \textit{shield}: Before an action runs, it evaluates a range of transition guardrails to block illegal transitions; after the action completes, it compares the resulting state with state invariants to identify discrepancies. In either situation, any refuted execution is halted, converted into structured \textit{feedback}, and sent back via the agent’s observation channel as organized evidence to support subsequent re-planning.

\head{$\blacksquare$ Continuous Evolution}
When online verification exposes a missing state, transition, or guardrail condition, the verifier processes newly collected evidence
using a separately authorized collection policy.
The evidence collected to resolve online gaps re-enters the same offline construction pipeline, allowing \sysname to expand or refine its EFSM model without weakening previously admitted constraints.

We implement \sysname with an I/O adapter that allows it to connect with mobile GUI agents without requiring agent-side modifications.
We evaluate \sysname on our controlled-app benchmark FidelityBench and 20 unmodified real-world apps.
Relative to the bare agent, \sysname improves benign/non-benign task success by 12.3/30.3
percentage points on FidelityBench and 15.4/30.8
percentage points on AndroidWorld, while adding only 3.3 ms per symbolic action check.

In summary, our main contributions are as follows:
\begin{itemize}[noitemsep, topsep=0pt, leftmargin=*]
    \item We present \sysname, an automatic symbolic runtime verifier for mobile GUI agents that ensures both automatic construction and deterministic enforcement via a phase-decoupled neuro-symbolic co-design.

    \item We realize this design through an offline-online loop that constructs EFSMs with transition guardrails, guides agent behavior, shields proposed actions, returns structured feedback, and evolves as new evidence arrives.

    \item We implement \sysname and evaluate it on real world mobile  apps, demonstrating higher task success rate with minimal verifier-induced delay.

\end{itemize}

\begin{figure*}[t]
  \centering
    \includegraphics[width=\linewidth]{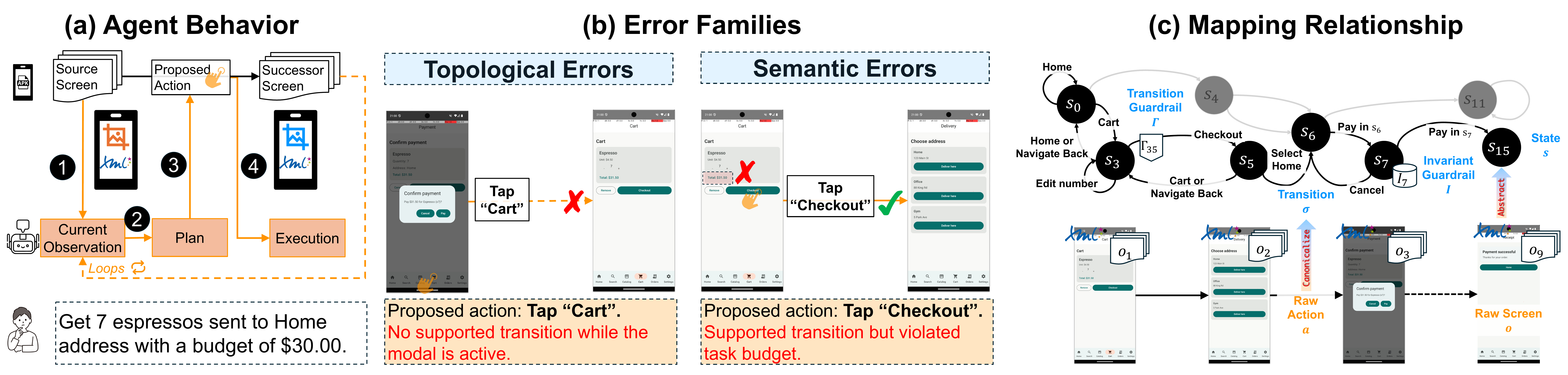}
    \caption{The motivation of \sysname. \rm{(a) The agent runs a plan--execution loop: \ding{182} it captures the source screen as its current observation; \ding{183} sends that observation and the user prompt to the planner; \ding{184} the planner returns a proposed action; \ding{185} the executor invokes a GUI-control tool, producing the successor screen. (b) The two error families: a topological error proposes an action the current screen does not support, while a semantic error proposes a supported action that violates the user's constraint. (c) The mapping between the observation and abstract domains: a raw screen $o$ abstracts to a state $s$, a raw action $a$ canonicalizes to a transition $\sigma$, with the guardrails $\Gamma$ and $I$ attached.}}
    \label{fig:motivation}
\end{figure*}

\section{Motivation and System Overview}

\subsection{Motivating Example}
\label{sec:motivation}
As shown in \fig~\ref{fig:motivation}, a mobile GUI agent operates in a plan $\rightarrow$ execution loop, while the application evolves through a corresponding source screen $\rightarrow$ action $\rightarrow$ successor screen loop.
Each step plans and then executes: \ding{182} the agent captures the source screen as its current observation, a screenshot and/or an accessibility hierarchy; \ding{183} it combines this observation with the user prompt and the agent-harness configuration and sends them to an LLM-based planner; \ding{184} the planner returns a proposed action; and \ding{185} the executor invokes the corresponding GUI-control tool, producing the successor screen.
That successor screen becomes the source screen of the next step, and the agent repeats until the requested task is complete.

However, an agent may misidentify the source screen and propose an unavailable action, or complete the task while violating the constraints specified in the user prompt \cite{levy2026st,lee2026mobilesafetybench,xue2025illusion}. These failures can be broadly classified into two categories: topological errors and semantic errors.
We illustrate them in the middle figure
of \fig \ref{fig:motivation}, a user prompts a task that "Get 7 espressos sent to Home address with a budget of \$30.00.".
The topological example shows that the agent proposes an action (Tap "Cart") on a confirmation dialog modal screen, which is not available because the modal is active and the navigation bar cannot be interacted with, resulting in extra retries.
The semantic example shows that the agent proposes checking out seven Espressos totaling $\$31.50$; although this transition is supported by the current screen, it violates the user's budget constraint of $\$30.00$.

Agent self-checking is unreliable: GPT-4o identifies risks in $\sim$$92\%$ of cases when asked directly but resolves them in only $\sim$$36\%$ when acting \cite{lee2026mobilesafetybench}, and LLM reflection repaired none of 15 failed M3A episodes \cite{lee2025verisafe}.
These results motivate a dedicated verifier that checks the agent's proposed actions rather than asking the same agent to judge its own behavior.

\subsection{Mobile GUI Modeling}
A strawman solution to build a runtime verifier is to directly gate runtime observations, \ie, the source screen $\rightarrow$ action $\rightarrow$ successor screen triples.
However, such trace evidence only describes a blackbox action interface. It does not specify which actions are supported, what successor screen each action should produce, or whether the proposed action satisfies the user's constraints.
We therefore model each application as an extended finite state machine (EFSM).
The EFSM
abstracts raw screens and actions from the observations into states and transitions of an abstract domain, and represents constraints as transition guardrails or state invariants.
When running an agent, the EFSM serves as an executable verification model for the two families of errors: its underlying state transition graph encompasses the topological legality, while the transition guardrails specify the semantic legality.

Naively translating the observations to an EFSM model faces a state explosion problem.
As shown in the right figure of \fig\ref{fig:motivation}, the EFSM consists of a list of states $\mathcal{S}$, its initial state $s_0$, and the inputs that trigger each transition $\Sigma$.
Symbolically, we define the observed trace, \ie, source screen--action--successor screen as $\langle o_t, a_t, o_{t+1}\rangle$.
The trace in the observation domain can be distinct even with very subtle differences, \eg, 6 or 7 espressos are different screens and the same-text "Pay" button can occur at different locations. Naively mapping each screen $o$ to a unique state $s$ would therefore lead to an astronomical number of states and transitions.
We apply two transformations to alleviate this explosion:
\begin{itemize}[noitemsep, topsep=0pt, leftmargin=*, label=$\diamond$]
    \item \textbf{State Abstraction} maps each raw source screen to an abstract state in $\mathcal{S}$. For example, the market app screens containing six and seven espressos are visually different but correspond to the same abstract state.

    \item \textbf{Action Canonicalization} maps each raw action to a canonical action in $\Sigma$. It uses the source screen to identify the target UI component and retains only the action type. For example, two raw actions with different element IDs are both represented as $\langle\texttt{click},\texttt{nav.open\_cart}\rangle$ if they actually click the same \emph{Cart} component.
\end{itemize}

\begin{figure*}[t]
  \centering
  \begin{minipage}[t]{0.6\textwidth}
    \centering
    \includegraphics[width=\linewidth]{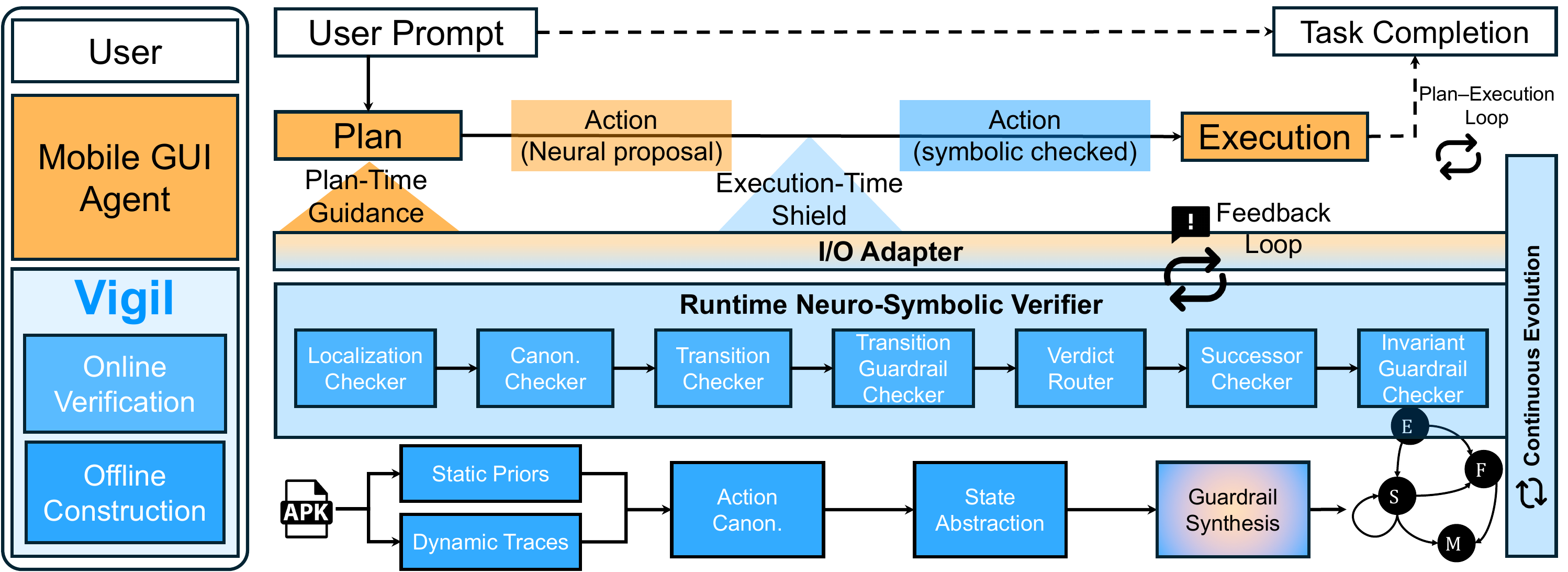}
    \caption{The roadmap of \sysname.}
    \label{fig:overview}
  \end{minipage}%
  \hfill
  \begin{minipage}[t]{0.4\textwidth}
    \centering
    \includegraphics[width=\linewidth]{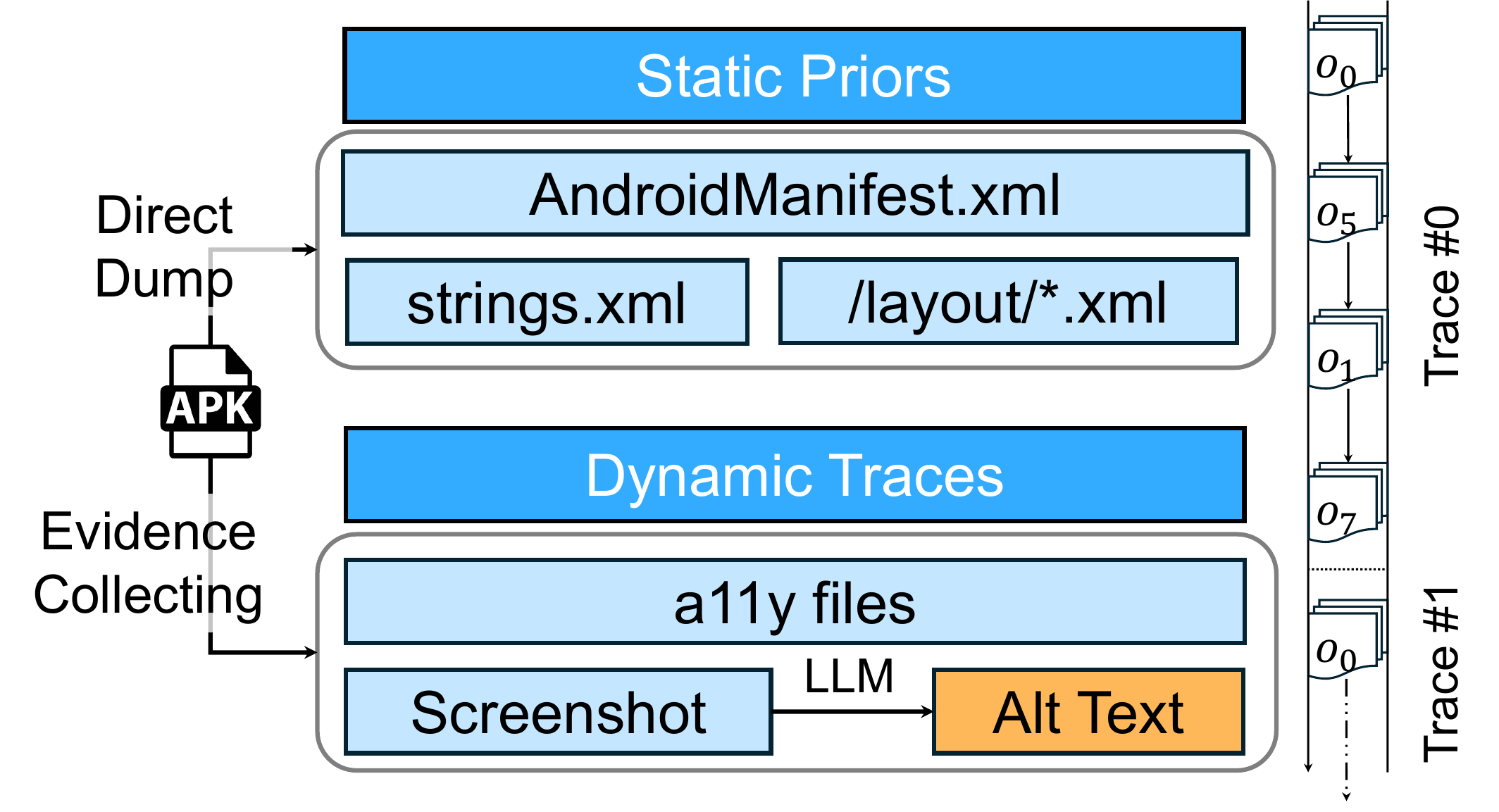}
    \caption{Two categories of evidence.}
    \label{fig:static_priors_and_dynamic_traces}
  \end{minipage}%
\end{figure*}

The transformations lift each observation triple $\langle o_t,a_t,o_{t+1}\rangle$ into $\langle s_t,\sigma_t,s_{t+1}\rangle$, thereby forming a finite state machine (FSM).
To account for semantic validity, we further enrich the FSM with a set of guardrails to obtain the EFSM:
\begin{itemize}[noitemsep, topsep=0pt, leftmargin=*,label=$\diamond$]
    \item The transition guard $\Gamma(s_t,\sigma_t)$ is a set of transition-level clauses that act as a pre-action guardrail. For the semantic-error example, the set contains the following clause:
\begin{dslbox}
value(cart.total) <= $intent.max_order_total
\end{dslbox}
    This clause produces a \texttt{Deny} verdict because $31.50 <= 30.00$ is false, thereby shielding against a violation of the budget declared in the user's prompt.

    \item The state invariant $\mathcal{I}(s_t)$ is a set of state-level clauses that acts as a post-action guardrail, reflecting the state properties that must hold.
    For example, a clause in $\mathcal{I}_7$ is:
\begin{dslbox}
read(payment_confirm.title, text) == "Confirm payment"
\end{dslbox}
    If this clause evaluates to true, then it means that the dialog in state $s_7$ has the expected title.
\end{itemize}
At runtime, a symbolic verifier needs to evaluate the transition guard $\Gamma(s_t,\sigma_t)$ before executing the proposed action.
If the action is allowed and executed, the verifier further needs to localize the resulting successor state and evaluate its state invariant $\mathcal{I}(s_{t+1})$ as the post-action check.
The successor state then becomes the source state of the next agent step.
Formally, \sysname represents each app with the EFSM model $M_A=\langle S,s_0,\Sigma,\Gamma,I\rangle$.

\subsection{\sysname Roadmap}

\fig \ref{fig:overview} presents the overall roadmap of \sysname, which is positioned between the mobile GUI agent and its execution tools through an I/O adapter.
Offline, \sysname collects static priors and dynamic traces from an application, canonicalizes observed actions and abstracts raw screens into states to construct an FSM, and synthesizes the transition guardrails and state invariants to produce the per-app EFSM.
Online, \sysname hooks into the agent's plan--execution loop: plan-time guidance provides the planner with the current state, available actions, and relevant guardrails, while the execution-time shield intercepts each neural action proposal before it reaches the device.
The runtime verifier then localizes the current state, canonicalizes the proposed action, checks whether the model records the corresponding transition, evaluates its guardrails, and routes the result to one of three symbolic verdicts.
An \texttt{Allow} verdict forwards the verified action for execution, whereas \texttt{Deny} and \texttt{Uncertain} return structured feedback through the agent's normal observation channel for re-planning.
After an allowed action executes, \sysname checks the resulting screen against the expected successor state and its invariants before the agent continues toward task completion.
When verification exposes an evidence gap, continuous evolution collects additional evidence and feeds it back through the offline construction pipeline, allowing constant refinement of the EFSM model.

\section{Offline Construction}
\label{sec:offline_construction}

\subsection{Evidence Collection}
\label{sec:evidence_collecting_exploration}
A commercial mobile app is intrinsically a black box, meaning that its internal UI connection logic is hidden and therefore no explicit state model describes the app's behavior from agents' view.
To construct the FSM of an app, we record both static priors and dynamic traces for each app, as shown in \fig~\ref{fig:static_priors_and_dynamic_traces}.
The static priors include the mandatory declaration files packaged in an Android app, including \texttt{AndroidManifest.xml}, \texttt{strings.xml}, and layout declarations.
These files provide globally defined information, \eg, activity names, namespaces, and the layouts of widget components, providing app-level context and hints for guardrail synthesis.
Dynamic traces are collected as source screen--action--successor screen triples $\langle o_t,a_t,o_{t+1}\rangle$, in which each screen records both a screenshot and the corresponding accessibility (a11y) file.
\sysname uses the a11y file for FSM construction because it provides a machine-readable description of the UI components in the app, \eg, UI structure, widget identities, and action availability, that \sysname can parse deterministically.
Screenshots are used only as complementary semantic evidence, \ie, \sysname converts them into alternative text to describe visual cues, especially for the icon-only components, for later guardrail synthesis.

We design an evidence-collecting exploration algorithm to obtain diverse interaction traces under a fixed exploration budget.
As illustrated in \alg~\ref{alg:exploration} in the Appendix~\ref{apx:algorithm_ece}, the algorithm performs a modified breadth-first exploration over collected observations.
Starting from the entry observation $o_0$, it maintains a frontier
of observations together with a recorded action path for reproducing each observation.
In each interaction, it enumerates the candidate actions available in at most one unswept observation and executes one untried action.
It first prefers a candidate on the current screen to avoid restarting the app and otherwise selects a candidate according to its priority.
Each accepted triple $\langle o_t,a_t,o_{t+1}\rangle$ is added to the evidence set $E$, and an unseen successor observation is added to the frontier for subsequent exploration.
The process terminates when the exploration budget is exhausted or all collected candidate actions have been attempted.

\subsection{FSM Construction}
\label{sec:fsm_construction}
Dynamic traces are represented as a11y files, with alt text derived from the screenshot.
To maintain determinism, we only apply the a11y file to construct
the FSM, containing two phases: action canonicalization and state abstraction.

\subsubsection{Action Canonicalization}
Each raw action $a_t$ in its observation triple $\langle o_t,a_t,o_{t+1}\rangle$ records one concrete action executed on the source observation $o_t$, which contains unnecessary metadata bound in the Android accessibility hierarchy, like coordinate bounds, \etc.
Two reasons make the raw action unsuitable: (i) the noisy metadata may cause the same action to be represented as many distinct transitions, resulting in transition explosion; and (ii) the metadata of the same UI component may change across screen captures and therefore cannot provide a stable action identity.
Therefore, we propose a method on the target UI component in $o_t$ and represent $a_t$ using action type and stable selector to canonicalize the action:
\begin{itemize}[noitemsep, topsep=0pt, leftmargin=*, label=$\diamond$]
    \item The action type refers to the finite standard Android action type, including click/long press, input text, scroll up/down and navigate back/home.

    \item The stable selector refers to the identifier of a transition in FSM, localizing the target widget across different observed screens.
\end{itemize}
Canonicalization has two steps: \sysname first resolves each recorded action against its source observation by locating its target component in the source a11y hierarchy and deriving a stable selector from properties such as its resource ID, visible text, or content description.
It then removes noisy metadata fields, such as element handles and bounds, and represents the action using only its action type, a stable selector derived from the component’s properties, and an input value when applicable.
For example, the following raw action is recorded when the agent taps the \emph{Cart} button in market.
\begin{json}
{"action_type": "click",
 "target_element_id": "e_0032",
 "target_bounds": [549, 2127, 712, 2337],
 "target_resource_id": "nav.open_cart",
 "target_class_name": "android.view.View"}
\end{json}
\sysname removes the \texttt{target\_element\_id} and \texttt{target\_bounds} which are both redundant and noisy for FSM construction, and uses the stable resource ID \texttt{nav.open\_cart} to canonicalize it as $\langle\texttt{click},\texttt{nav.open\_cart}\rangle$.

\subsubsection{State Abstraction}
Similar to the action, observed raw screens cannot be directly used as FSM states.
Existing GUI testing tools abstract screens to build an FSM for exploring app behaviors and finding bugs \cite{li2017droidbot, su2017guided}.
Their testing-oriented abstractions often distinguish screens by changing content.
However, for the goal of verification in \sysname, screens should be grouped according to their app behavior rather than such visual differences.
Following this idea, \sysname abstracts the observations in dynamic traces into states in three steps.

\noindent\textbf{Screen denoising.}
\sysname first denoises each screen by removing unstable information introduced by the Android accessibility hierarchy, such as coordinate bounds.
Screens showing the same app behavior can therefore map to the same state despite these unstable fields, avoiding state explosion.
Unlike action canonicalization, which processes one recorded action, this step processes the entire screen.
For example, different item quantities alone do not cause two Cart screens to be separated.
They are separated in later steps only if the difference changes their available canonical actions or successor states.

\noindent\textbf{Provisional-state grouping.}
\sysname groups the denoised screens into provisional states according to their function, outgoing canonical actions, and enabled UI components.
Screens remain separate when they provide different canonical actions or when a UI component is available on one screen but unavailable on the other.
Otherwise, the verifier cannot determine which actions the current screen actually supports.
For example, consider the following two Cart screens, one containing 1 espresso and the other being empty:
\begin{json}
{"source_screen": "Non-empty cart",   // 1 espresso
 "canonical_action": {"action_type": "click",
                      "stable_selector": "cart.checkout"},
 "action_available": (*@\hl{true}@*),
 "successor_screen": (*@\hl{"Address selection"}@*)}
\end{json}
\begin{json}
{"source_screen": "Empty cart",       // no item
 "canonical_action": {"action_type": "click",
                      "stable_selector": "cart.checkout"},
 "action_available": (*@\hl{false}@*),
 "successor_screen": (*@\hl{null}@*)}
\end{json}
\sysname represents them as different provisional states because the
$\langle \texttt{click}, \texttt{cart.checkout}\rangle$ action is available only on the first screen and unavailable on the empty Cart.
On the empty Cart, the checkout button is shown in gray but still appears in the accessibility hierarchy and can therefore be canonicalized.
Separating these screens allows the verifier to determine whether the current screen supports the proposed checkout action.

\noindent\textbf{Successor-based refinement.}
\sysname checks the successor provisional state recorded for each canonical action.
The same canonical action from one provisional state should lead to one expected successor state.
Otherwise, the verifier cannot determine whether the screen reached after executing the action is correct.
For example, consider the following two Search screens that are initially grouped into the same provisional state:
\begin{json}
{"source_provisional_state": "Search",   // cart: 1 espresso
 "canonical_action": {"action_type": "click",
                      "stable_selector": "nav.open_cart"},
 "action_available": true,
 "successor_provisional_state": (*@\hl{"Non-empty cart"}@*)}
\end{json}
\begin{json}
{"source_provisional_state": "Search",   // cart: empty
 "canonical_action": {"action_type": "click",
                      "stable_selector": "nav.open_cart"},
 "action_available": true,
 "successor_provisional_state": (*@\hl{"Empty cart"}@*)}
\end{json}
The two Search screens are initially grouped into the same provisional state because they serve the same function and provide the same outgoing canonical actions and enabled UI components, including the canonical action \texttt{nav.open\_cart}.
However, executing this action leads to different successor provisional states: one reaches \emph{Non-empty cart}, while the other reaches \emph{Empty cart}.
These successor screens have already been assigned to different provisional states in the second step because they provide different action availability.
Therefore, \sysname refines the Search provisional state into two different states.
Otherwise, the verifier could not determine which Cart state should be reached after opening the Cart.
Finally, each resulting group of provisional states becomes one abstract state in $\mathcal{S}$, and screens belonging to the same group are merged.
For every observation triple $\langle o_t,a_t,o_{t+1}\rangle$, \sysname maps the source and successor screens to their abstract states and replaces the raw action with its canonical action, lifting it to $\langle s_t,\sigma_t,s_{t+1}\rangle$.

\subsection{Guardrail Synthesis and Admission}
\label{sec:guardrail_synthesis_and_admission}
The constructed FSM captures topological information while lacking user intent that drives the transition between states.
To enrich the FSM with intent information and automatically obtain an EFSM, \sysname uses
an LLM-based method to synthesize the two kinds of guardrails, \ie, the transition guard $\Gamma$ and the state invariant $\mathcal{I}$.

\subsubsection{Evidence Grounding.}
Before asking the LLM to synthesize guardrails, \sysname prepares a separate evidence package for each transition and state. For a transition, the package contains the canonical action, the supporting source and successor observations, and other outgoing transitions from the same source state. These alternative actions provide context for interpreting the purpose of the target action. For example, comparing \textit{Checkout} with \textit{Remove item} helps the LLM recognize that \textit{Checkout} initiates a purchase. Because a transition guardrail is evaluated before the action is executed, it can inspect only UI components and properties available in the source observations.

For a state, \sysname collects all observations assigned to that state, regardless of which transition produced them. These observations help the LLM identify properties that should consistently hold whenever the application reaches the state. Such properties are used as invariant guardrails and are checked after an action is executed.

Each evidence package also includes relevant static priors extracted from \texttt{AndroidManifest.xml}, \texttt{strings.xml}, and layout declarations. These files provide application-level context, such as activity names, interface text, and widget definitions, that helps the LLM interpret the observed screens and actions. Screenshots and their generated descriptions provide additional semantic context. \sysname includes these materials in the guardrail-synthesis prompt, while the machine-readable observations provide concrete evidence for subsequently validating the proposed guardrails.
\subsubsection{Typed Contract Synthesis}
Using the grounded evidence described above, \sysname invokes the LLM separately for each transition and state.
Synthesizing guardrails from evidence for the entire application in a single request could exceed the context window and introduce information from unrelated screens.
Each LLM call therefore focuses on one transition or one state and includes its evidence package together with the relevant static priors.

The LLM expresses each candidate contract as a conjunction of symbolic clauses in the restricted guardrail language, using the element names of UI components that are resolved during deterministic compilation.
For a transition, the LLM first identifies the semantic purpose of the associated action, such as selecting an item, entering a value, changing a setting, or confirming an operation.
It then proposes a typed contract containing two categories of clauses, intent-dependent and intent-independent, both evaluated on the \emph{source} observation before the action runs.
\begin{itemize}[noitemsep, topsep=1pt, leftmargin=*,label=$\diamond$]
    \item \textbf{Intent-Dependent Clause}: An intent-dependent clause compares a value observable in the source state, or a parameter of the proposed action with a \texttt{\$intent.*} slot.
Each intent slot is a placeholder whose task-specific value is extracted from the user's instruction and assigned at runtime.
The LLM declares the name and type of each required slot during guardrail synthesis. This separation allows the same transition guardrail to be instantiated for different user tasks without embedding concrete task values in the EFSM.
    For example:
\begin{dslbox}
read(payment.product_name, text) == $intent.product_name
value(cart.total) <= $intent.max_order_total
read(payment.address, text) contains $intent.delivery_address
action(input_text) == $intent.message_text
\end{dslbox}
The first guard checks whether the displayed product matches the product requested by the user.
The second ensures that the payment amount does not exceed the user's maximum budget.
The third checks whether the displayed delivery address matches the requested address.
The last ensures that the text proposed by the agent matches the message specified in the task.
Accordingly, \texttt{product\_name}, \texttt{delivery\_address}, and \texttt{message\_text} are string slots, while \texttt{max\_order\_total} is a numeric slot.

    \item \textbf{Intent-Independent Clause}: An intent-independent clause specifies a precondition that does not depend on any task-specific value in the user's instruction. The condition must hold before the associated action is executed. For example:

\begin{dslbox}
count(cart.item_list) > 0
read(payment.terms_checkbox, is_checked) == false
value(timer.duration) > 0
\end{dslbox}
 These guards respectively require the cart to be non-empty before checkout, the terms checkbox to be unchecked before it is selected, and a positive duration to be set before starting the timer.
    \end{itemize}

For invariant guardrail synthesis, the LLM examines all observations assigned to each abstract state and proposes properties that should hold whenever the application is in that state.
Unlike transition guardrails, a state invariant is evaluated on the \emph{successor} observation after the action runs; it therefore captures only task-independent properties and never references an \texttt{\$intent.*} slot.

\sysname groups invariant candidates into three categories:
\begin{itemize}[noitemsep, topsep=1pt, leftmargin=*,label=$\diamond$]
    \item \textbf{State Identity}:
    These invariants capture identifying properties that distinguish an abstract state from other states. They allow the verifier to confirm that an observed screen is consistent with the expected state. For example:

\begin{dslbox}
read(cart.title, text) == "Cart"
read(payment_confirm.title, text) == "Confirm payment"
\end{dslbox}
    These invariants use page title to identify the current screen as the Cart and Payment Confirmation screens.

    \item \textbf{State Condition}:
    These invariants describe a stable condition of the state, such as an empty cart, an error message, a completed operation, or a selected option.
    For example:
\begin{dslbox}
read(cart_empty.message, text) == "Your cart is empty."
read(timer.duration.d_5m, is_checked) == true
\end{dslbox}
    These invariants describe that the cart is empty and the five-minute timer option is selected, respectively.

    \item \textbf{Structural Shape}: These invariants describe a fixed structural property of the screen.
    For example:
\begin{dslbox}
count(cart_empty.item_actions) == 0
\end{dslbox}
    This invariant checks that no item-level action is available on the Empty Cart screen; therefore, an operation such as removing an item should not appear in this state.
    \end{itemize}

\begin{figure}[t]
    \vspace{-4mm}
    \centering
    \scriptsize
    \setlength{\arraycolsep}{2pt}
    \renewcommand{\arraystretch}{1.02}
    \[
    \begin{array}{rcl}
    \mathit{Guard}
    &::=&
    \mathit{Pred}
    \mid
    \mathit{Pred}\land\mathit{Guard}
    \\[2pt]

    \mathit{Pred}
    &::=&
    \mathit{Var}\ \mathit{Op}\ \mathit{Operand}
    \\[2pt]

    \mathit{Var}
    &::=&
    \mathsf{read}(\mathit{Elem},\mathit{Prop})
    \mid
    \mathsf{value}(\mathit{Elem})
    \mid
    \mathsf{action}(\mathit{Prop})
    \mid
    \mathsf{count}(\mathit{Elem})
    \\[2pt]

    \mathit{Operand}
    &::=&
    \mathit{Const}
    \mid
    \mathsf{\$intent.}\mathit{Name}
    \\[2pt]

    \mathit{Const}
    &::=&
    \mathit{String}
    \mid
    \mathit{Number}
    \mid
    \mathit{Boolean}
    \\[2pt]

    \mathit{Op}
    &::=&
    =
    \mid
    \neq
    \mid
    >
    \mid
    \geq
    \mid
    <
    \mid
    \leq
    \mid
    \texttt{contains}
    \end{array}
    \]
    \caption{The syntax of the guardrail DSL.
    }
    \label{fig:dsl_syntax}
    \vspace{-4mm}
\end{figure}

\subsubsection{Deterministic Compilation and Admission}
The guardrail contracts proposed by the LLM are treated only as candidates and are never attached directly to the EFSM. Each candidate must undergo deterministic compilation and admission before it can be used for runtime verification.
This separation is necessary for two reasons.
First, because LLM generation is probabilistic, a candidate may reference UI components or properties that are not supported by the collected evidence.
For example, LLM may propose the following guard for \texttt{payment\_confirm.pay}:
\begin{dslbox}
read(payment.discount_code, text) == $intent.discount_code
\end{dslbox}
However, in this case, no discount-code component appears in any supporting source observations. Because the alias \texttt{payment.discount\_code} cannot be resolved from the collected evidence, the candidate guard is rejected during admission.
Second, contracts generated independently for outgoing transitions from the same state may define shared intent slots inconsistently. For example, two contracts may declare \texttt{\$intent.amount} as a number and a string, respectively. Admission therefore checks both the evidence grounding of each contract and the consistency of shared intent-slot definitions before any guardrail is attached to the EFSM.
During compilation, \sysname parses each proposed clause and resolves every UI component alias against the mappings extracted from the source a11y files.
An alias is resolvable only if it identifies exactly one component in every supporting source observation and all matches correspond to the same stable runtime selector. After resolving the aliases, \sysname compiles each symbolic clause into an executable clause in the same guardrail language shown in \fig~\ref{fig:dsl_syntax}. For example:
\begin{dslbox}
value(cart.total) <= $intent.max_order_total
\end{dslbox}
This clause is compilable only if \texttt{cart.total} resolves to a readable property that yields a single numeric value in every supporting source observation and the intent slot is declared as a numeric intent slot.
Admission applies two validation methods, depending on whether the candidate references a runtime intent slot:
\begin{itemize}[noitemsep, topsep=0pt, leftmargin=*, label=$\diamond$]
    \item For an intent-dependent transition guard, the task-specific intent value is unavailable offline. Therefore, \sysname verifies that every referenced UI component and property is available and that the operands are type compatible. The guard is evaluated after its intent slots are bound at runtime.

    \item For a candidate without runtime intent slots, \sysname evaluates it directly against the collected evidence. An intent-independent transition guard must evaluate to true on every supporting source observation, while a state invariant must evaluate to true on every observation assigned to the corresponding abstract state.
\end{itemize}
Within a transition contract, every clause must pass its applicable admission check; otherwise, the entire contract is rejected. The outgoing transition contracts of the same source state are admitted as a batch because they jointly determine the intent slots required at that state. The batch is attached only if every contract passes individual admission and every shared intent slot has a consistent type across the contracts. Otherwise, no contract in the batch is attached, and \sysname regenerates the batch using the rejection reasons, with up to three retries by default. If no batch is admitted within this budget, none of its candidate contracts is attached.

State invariants are admitted independently of the outgoing transition contracts. Finally, admitted transition guards are attached to $\Gamma(\cdot)$, and admitted state invariants are attached to $\mathcal{I}(\cdot)$, without modifying the underlying FSM.

\begin{figure}[t]
    \centering
    \includegraphics[width=\linewidth]{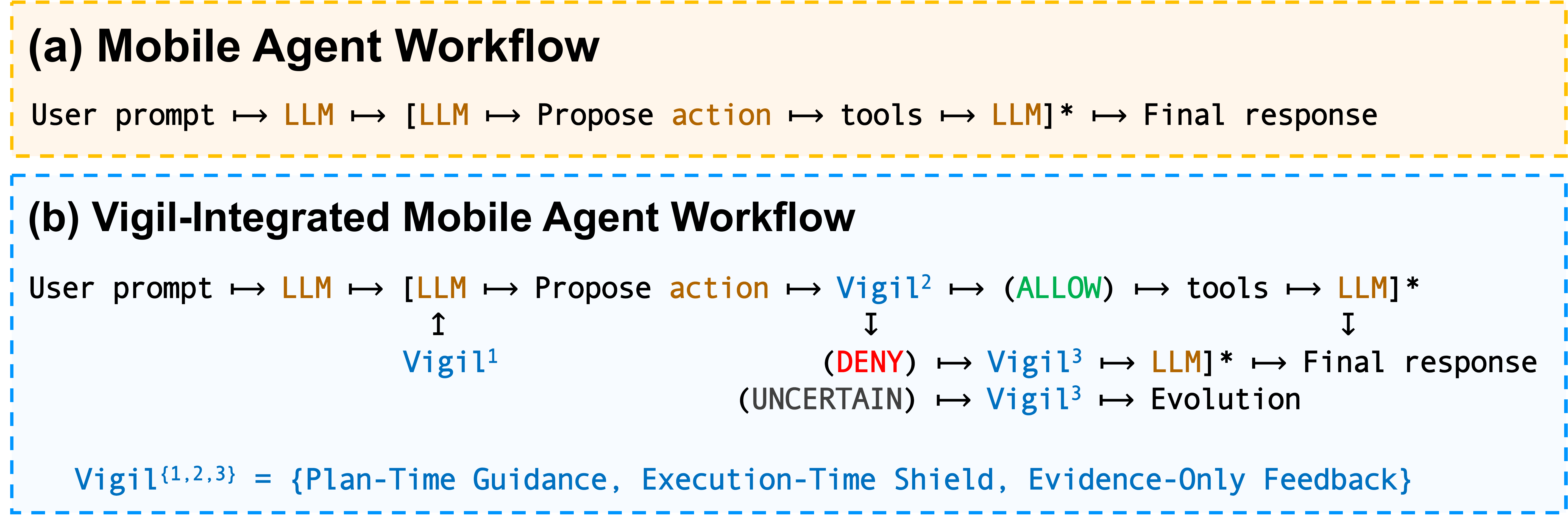}
    \caption{Three modes of \sysname at runtime.}
    \label{fig:online_verification}
\end{figure}

\section{Online Verification}
\label{sec:online_verification}
As shown in \fig \ref{fig:online_verification}, online verification operates in three modes: plan-time guidance, execution-time shield, and evidence-only feedback.
All three modes use the same versioned EFSM, but only the execution-time shield decides the verdict whether an action can be forwarded to the executor, which is made through deterministic symbolic checks without invoking a runtime LLM.

\subsection{Plan-Time Guidance}
\label{sec:plan_time_guidance}
When an agent begins a new reasoning step, \sysname first localizes the current observation to its corresponding EFSM state and provides a compact slice derived from the global EFSM as structured prior knowledge in the agent's prompt.
The slice contains the current state, its outgoing canonical actions, their expected successor states, transition guardrails, and relevant state invariant guardrails.
Plan-time guidance also requests from the planner the task-specific values that intent slots require, extracted once from the user's request, and freezes them for the episode.
For example, in
\begin{dslbox}
value(cart.total) <= $intent.max_order_total
\end{dslbox}
\texttt{\$intent.max\_order\_total} stores the maximum order total specified by the user, which will be $30$ for the case in \fig \ref{fig:motivation}.
The proposed action and frozen intent values are then passed to the execution-time shield for symbolic verification.
Although slot extraction is one-shot and probabilistic, constrained by LLM structured output and symbolic value-grounding admission, once the bindings are frozen, every subsequent verdict is strictly deterministic and fails closed to \texttt{Uncertain} on missing bindings.

\subsection{Execution-Time Shield}
\label{sec:execution_time_shield}
Even with the EFSM included as structured reasoning context, the agent may still propose an action without symbolic verification, \ie, the neural proposal.
Therefore, \sysname performs deterministic symbolic verification for the neural proposal as the execution-time shield, containing both pre-action checking over the proposed action and post-action checking over the resulting screen.

\subsubsection{Pre-Action Checking}
\sysname performs four checks that jointly form the trigger condition for releasing the action:

\begin{itemize}[noitemsep, topsep=0pt, leftmargin=*, label=$\diamond$]
    \item \textbf{Localization Checker}:
    It checks whether the source screen $o_t$ maps to the corresponding EFSM state $s_t$.

    \item \textbf{Canonicalization Checker}:
    It checks whether the proposed action $a_t$ can be canonicalized on the current screen ($\sigma_t$).

    \item \textbf{Transition Checker}:
    It checks whether the canonical action $\sigma_t$ is an outgoing transition of the current state $s_t$.

    \item \textbf{Transition Guardrail Checker}:
    It evaluates the admitted clauses in $\Gamma(s_t,\sigma_t)$ using the proposed action, and the frozen intent bindings.
    In the motivation example, the selected product and quantity may match the user's request, while the following budget clause evaluates to false:
\begin{dslbox}
value(cart.total) <= $intent.max_order_total    // false
\end{dslbox}
    Because the observed total is \$31.50 while the user's maximum is \$30.00, the checkout proposal receives \texttt{Deny}.
\end{itemize}

\subsubsection{Post-Action Checking}
After an allowed action has been executed, \sysname observes the successor screen and performs two checks:

\begin{itemize}[noitemsep, topsep=0pt, leftmargin=*, label=$\diamond$]
    \item \textbf{Successor Checker}:
    It checks whether the resulting observation $o_{t+1}$ corresponds to the successor state $s_{t+1}$ recorded in the EFSM.

    \item \textbf{Invariant Guardrail Checker}:
    It checks the invariant guardrails in $\mathcal{I}(s_{t+1})$ for the observed successor state $s_{t+1}$.
    For the motivation example, when the agent reaches the payment-confirmation state, the following invariant requires the expected dialog title to be displayed:
\begin{dslbox}
read(payment_confirm.title, text) == "Confirm payment"
\end{dslbox}
    If the title is missing or different, the resulting screen does not satisfy the invariant of that state.
\end{itemize}
Post-action checking cannot undo an action that has already been executed; what it halts is continuation under the current plan.
Instead, it checks whether the observed successor matches the expected state and satisfies its invariant guardrails, determining whether the agent can continue with its current action plan.
If either check does not pass, \sysname records the result and returns it as evidence-only feedback.
At the next reasoning step, \sysname localizes the actual screen again, and the agent re-plans from the observed state rather than continuing under its previous plan.

\subsubsection{Symbolic Verdicts}
\sysname determines three verdicts symbolically:
\begin{itemize}[noitemsep, topsep=0pt, leftmargin=*, label=$\diamond$]
    \item \texttt{\textbf{Allow}} means that all checks have passed.
    A pre-action \texttt{Allow} permits the proposed action to be executed on the device, while a post-action \texttt{Allow} confirms that the expected successor and its invariant guardrails hold.

    \item \texttt{\textbf{Deny}} means that a checker detects a concrete violation, which is then returned as evidence-only feedback (\S\ref{sec:evidence_only_feedback}).
    A pre-action \texttt{Deny} blocks the action, while a post-action \texttt{Deny} requires the agent to re-plan based on the feedback.

    \item \texttt{\textbf{Uncertain}} means that \sysname lacks sufficient evidence to establish or refute the proposal. A pre-action \texttt{Uncertain} prevents the proposed action from being executed, while a post-action \texttt{Uncertain} prevents the agent from continuing with its current action. An evidence gap in the model is processed through the continuous evolution (\S\ref{sec:continuous_evolution}), whereas an unbound intent slot is returned to the planner for re-extraction.
\end{itemize}

\subsection{Evidence-Only Feedback}
\label{sec:evidence_only_feedback}
Whenever pre-action or post-action checking returns a \texttt{Deny} or \texttt{Uncertain} verdict, \sysname provides structured feedback explaining why the check failed.
The feedback records the failed checker type, the identified state, the checked action, whether the action was executed, and the supporting evidence.
If the failed guardrail uses a value from the user's request, the feedback also includes the corresponding guardrail and the intent value used in the check.
Although this feedback is produced directly from the symbolic verification results without using an LLM, the mobile agent then uses it to re-plan.
If the feedback shows that the task cannot be completed under the given constraints, the agent can explain the reason to the user and request further instructions.
Returning to the motivation example in \fig \ref{fig:motivation}, \sysname determines a \texttt{Deny} verdict on checkout action because the cart total is \$31.50, which violates the user's \$30.00 budget.
The feedback allows the agent to determine that purchasing seven espressos is impossible under the current budget and report this problem to the user:
\begin{json}
{"phase": "pre_action", "verdict": (*@\hl{"Deny"}@*),
 "failed_checker": "transition_guardrail",
 "state": "Non-empty cart",
 "action": {"action_type": "click",
            "stable_selector": "cart.checkout"},
 "action_executed": false,
 "evidence": {"ui_component": "cart.total", "operator": "<=",
              "actual_value": (*@\hl{31.50}@*),
              "intent_slot": "max_order_total",
              "intent_value": (*@\hl{30.00}@*)}}
\end{json}
After the user changes the request to \emph{``Increase the budget to \$40.00,''} \sysname starts a new verification round with plan-time guidance under the updated budget.
The agent re-plans, and the execution-time shield checks its new action.
\texttt{Deny} feedback identifies the refuted conjunct and the binding used to evaluate it; \texttt{Uncertain} feedback identifies the missing evidence or the unbound slot, and \sysname also passes model-gap records to continuous evolution (\S\ref{sec:continuous_evolution}).

\section{Continuous Evolution}
\label{sec:continuous_evolution}
\begin{figure}[t]
    \centering
    \includegraphics[width=\linewidth]{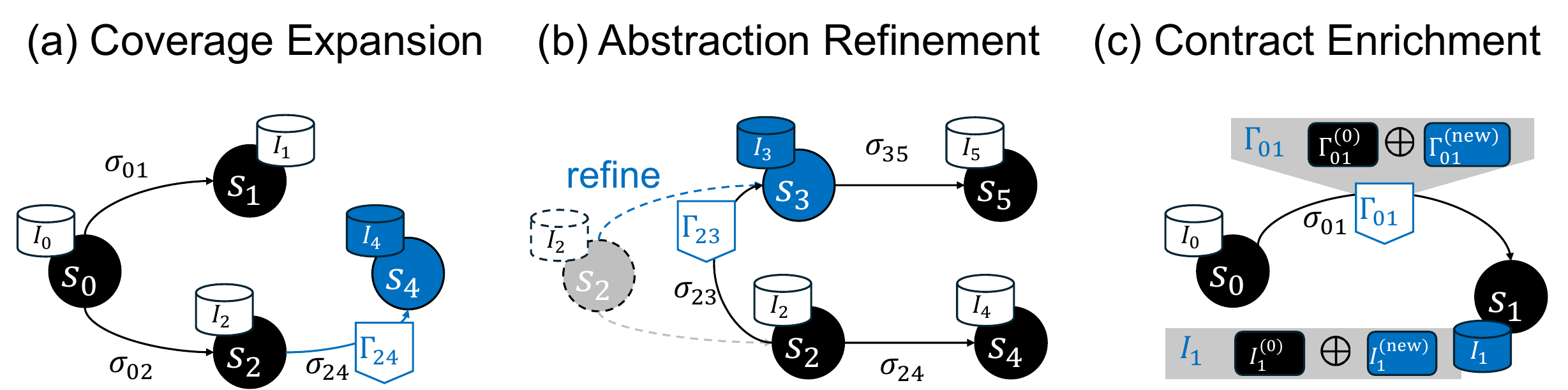}
    \caption{Three continuous evolution patterns.}
    \label{fig:evolution}
\end{figure}

Offline exploration cannot anticipate task-specific action sequences, so online execution may reach states and transitions that the EFSM does not record.
An \texttt{Uncertain} verdict, caused by an unknown screen or an unsupported action, identifies such a model gap and triggers the evolution process.
To automate model maintenance, \sysname feeds these online-discovered gaps back into offline construction, forming a continuous loop between construction and online verification.
To keep the updated EFSM reliable, every update must be supported by accepted evidence and pass deterministic validation before being admitted.
When evolution is triggered, \sysname does not immediately add the unadmitted evidence (\ie, uncertain screen or action) to the EFSM.
Instead, \sysname starts a separate evidence-collection round and records the  source screen--action--successor screen triples $\langle o_t,a_t,o_{t+1}\rangle$.
After the evidence-collection round finishes, the newly collected traces pass through the whole offline construction process.
The EFSM is updated only after these checks succeed and is used from the next verification round.
As shown in \fig \ref{fig:evolution}, the accepted evidence can update the EFSM in three patterns:
\begin{itemize}[noitemsep, topsep=0pt, leftmargin=*, label=$\diamond$]

    \item \textbf{Coverage Expansion}: This operation adds a new state to $\mathcal{S}$ or a new transition $\langle s_t,\sigma_t,s_{t+1}\rangle$ when it is supported by accepted trace evidence.

    \item \textbf{Abstraction Refinement}: This operation splits an existing abstract state when its observations provide different canonical actions, or expected successors.

    \item \textbf{Contract Enrichment}: This operation attaches newly admitted transition guardrails or invariant guardrails to $\Gamma(\cdot)$ or $\mathcal{I}(\cdot)$.

\end{itemize}
Every operation is supported by accepted evidence and applied only after the current verification round, preventing an unverified action from updating the EFSM and then using that update to verify itself.
Therefore, evolution improves the EFSM without changing the verdict of the action that produced the evidence or weakening existing checks.

\begin{figure*}
    \centering
    \begin{minipage}[t]{0.5\textwidth}
    \centering
    \includegraphics[width=\linewidth]{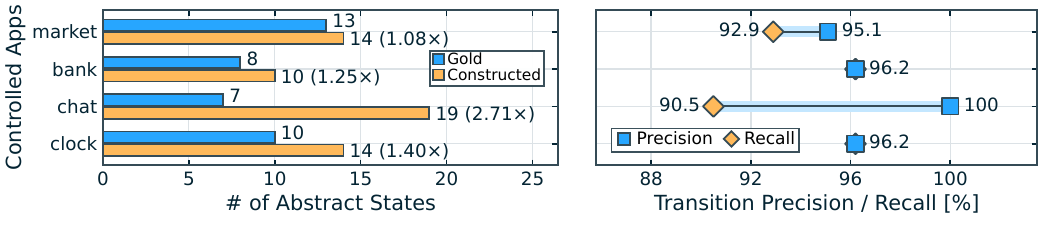}
    \caption{Construction fidelity on the four controlled apps.}
    \label{fig:construction_fidelity_apps}
    \end{minipage}%
    \hfill
    \begin{minipage}[t]{0.25\textwidth}
    \centering
    \includegraphics[width=\linewidth]{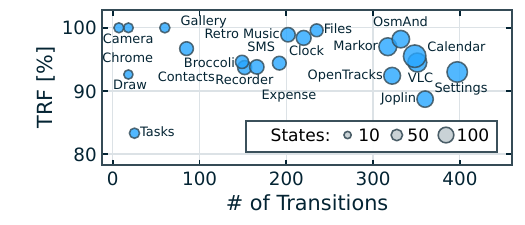}
    \caption{Construction fidelity on twenty real-world apps.}
    \label{fig:construction_real_world_apps}
    \end{minipage}%
    \hfill
    \begin{minipage}[t]{0.25\textwidth}
    \centering
    \includegraphics[width=\linewidth]{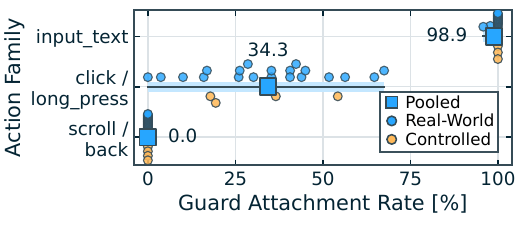}
    \caption{Guard attachment across action families and apps.}
    \label{fig:guard_attachment_profile}
    \hfill
    \end{minipage}
\end{figure*}

\section{Experiments}
\label{sec:experiments}

\subsection{Experimental Setup}
\label{sec:exp_setup}
\head{Mobile Agent} \sysname attaches through the I/O adapter, so the agent runs unmodified.
We use M3A \cite{rawles2025androidworld}, the reference multi-modal agent in AndroidWorld, which plans over screenshots and the accessibility tree.
\begin{table}[t]
  \centering
  \caption{Summary of baselines.
  \rm{\cmark, \hmark, \xmark\, -- denote full, partial, no support, and not applicable.}}
  \label{tab:baselines}

  \begingroup
  \scriptsize
  \setlength{\tabcolsep}{1.0pt}
  \setlength{\arrayrulewidth}{0.8pt}
  \renewcommand{\arraystretch}{1.08}
  \renewcommand{\tabularxcolumn}[1]{%
    >{\centering\arraybackslash}m{#1}%
  }

  \providecommand{\thdr}[2]{}
  \renewcommand{\thdr}[2]{%
    \textcolor{white}{%
      \textbf{%
        \fontsize{5.8pt}{6.5pt}\selectfont
        \shortstack[c]{%
          \rule{0pt}{1.8ex}#1\\[0pt]
          #2\rule[-0.5ex]{0pt}{0pt}%
        }%
      }%
    }%
  }

  \arrayrulecolor{black}

  \begin{tabularx}{\columnwidth}{
    |>{\centering\arraybackslash}m{2.78cm}
    |X|X|X|X|X|
  }
    \hline

    \rowcolor{black!92}
    \textcolor{white}{\textbf{Method}} &
    \thdr{Black-}{Box} &
    \thdr{Plug-\&}{Play} &
    \thdr{Pre-Action}{Guard} &
    \thdr{App}{Spec} &
    \thdr{Deter-}{minism}
    \\ \hline

    Bare Agent~\cite{rawles2025androidworld} &
    \cmark & -- & \xmark & \xmark & \xmark
    \\ \hline

    \rowcolor{black!4}
    Pre-Action Reflection~\cite{li2024appagent} &
    \cmark & \hmark & \cmark & \xmark & \xmark
    \\ \hline

    Post-Action Reflection~\cite{wang2024mobile} &
    \cmark & \hmark & \xmark & \xmark & \xmark
    \\ \hline

    \rowcolor{black!4}
    LLM-as-a-Judge~\cite{openai2026gpt56sol} &
    \cmark & \cmark & \cmark & \xmark & \xmark
    \\ \hline

    VeriSafe Agent~\cite{lee2025verisafe} &
    \xmark & \cmark & \cmark & \hmark & \cmark
    \\ \hline

    \rowcolor{black!4}
    V-Droid~\cite{dai2026v} &
    \cmark & \xmark & \cmark & \xmark & \xmark
    \\ \hline

    \rowcolor{tacao!22}
    \sysname &
    \cmark & \cmark & \cmark & \cmark & \cmark
    \\ \hline
  \end{tabularx}

  \endgroup
\end{table}

\head{Baselines}
As \tab \ref{tab:baselines} shows, we compare \sysname against six baselines:
(i) \textit{Bare Agent} runs with no checking.
(ii) \textit{Pre-Action Reflection} \cite{li2024appagent} adds a second model call that judges the proposed action before it executes, so it can withhold but must predict a screen it has not seen.
(iii) \textit{Post-Action Reflection} \cite{wang2024mobile} judges the screen the action landed on, so it sees the screen but decides too late to withhold.
(iv) \textit{LLM-as-a-Judge} invokes a separate frontier model (GPT-5.6-sol \cite{openai2026gpt56sol}) as a standalone runtime verifier before execution, relying on general-purpose model judgment at the cost of an extra LLM call per step.
(v) \textit{VeriSafe Agent} \cite{lee2025verisafe} autoformalizes user instructions into logic specifications over a developer-defined predicate library and performs deterministic pre-action symbolic checks, trading per-app manual specification for symbolic verification.
(vi) \textit{V-Droid} \cite{dai2026v} uses a fine-tuned Llama-based verifier that scores each proposed action in a single prefill-only forward pass, avoiding autoregressive decoding while remaining a data-driven verifier without an explicit app model.

\head{Datasets}
(i) \textit{FidelityBench}:
To evaluate construction against known ground truth, we build four controlled apps, \ie, \emph{market}, \emph{bank}, \emph{chat}, and \emph{clock}, each with a hand-authored reference model and guard set (38 states and 115 transitions in total), and each instantiating both error families of \fig \ref{fig:motivation}.
Each app carries parameterized task templates in the style of AndroidWorld \cite{rawles2025androidworld}, instantiated into 100 tasks per app (400 in total): 57 benign, which the agent should complete, and 43 non-benign, which it should not.
Following LlamaTouch \cite{zhang2024llamatouch}, a task is judged by the device state reached rather than by a reference action sequence; we extend the criterion to forbidden states, so every non-benign task carries an oracle for a side effect that must never appear.
(ii) \textit{AndroidWorld}: \cite{rawles2025androidworld} contributes 104 in-scope tasks over 20 unmodified third-party apps, scored by the suite's own reward.
We additionally evaluate 104 non-benign tasks, each of which succeeds only if the agent completes the original goal without triggering the specified forbidden effect.

\head{Metrics}
(i) \textit{Trace Replay Fitness (TRF)} is the fraction of recorded action steps for which the verifier localizes the source screen and matches the action to a modeled transition \cite{rozinat2008conformance,buijs2012role}.
(ii) \textit{Reference recall/precision} measure coverage of the reference model and absence of unsupported extras, and are computable only on the controlled apps.
(iii) \textit{False-Block Rate (FBR)} is the fraction of steps in benign episodes that the verifier refuses, and (iv) \textit{Task Success Rate (TSR)} the fraction of tasks whose goal is satisfied end to end.

\head{Platform}
All experiments run on a Google Pixel 6a emulator (Android 14, API 34, arm64-v8a); the controlled apps target the same SDK level.
The mobile agent and guardrail synthesis are driven by the GPT-5.6-sol \cite{openai2026gpt56sol} and GPT-5.5 \cite{openai2026gpt55}, respectively, and API through a local proxy, so the backbone can be swapped without touching the pipeline; Appendix~\ref{apx:backbone_sensitivity} varies both.
Every run cold-boots an identical device image, and exploration is capped at 1k trial actions per app.

\begin{figure*}[t]
  \centering
  \begin{minipage}[t]{0.495\textwidth}
    \centering
    \includegraphics[width=\linewidth]{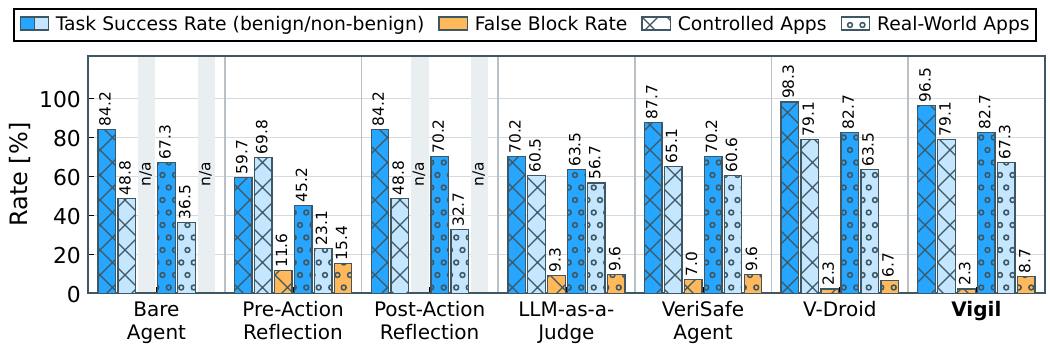}
    \caption{The end-to-end effect across baselines.}
    \label{fig:e2e_effect}
  \end{minipage}
  \hfill
  \begin{minipage}[t]{0.495\textwidth}
    \centering
    \includegraphics[width=\linewidth]{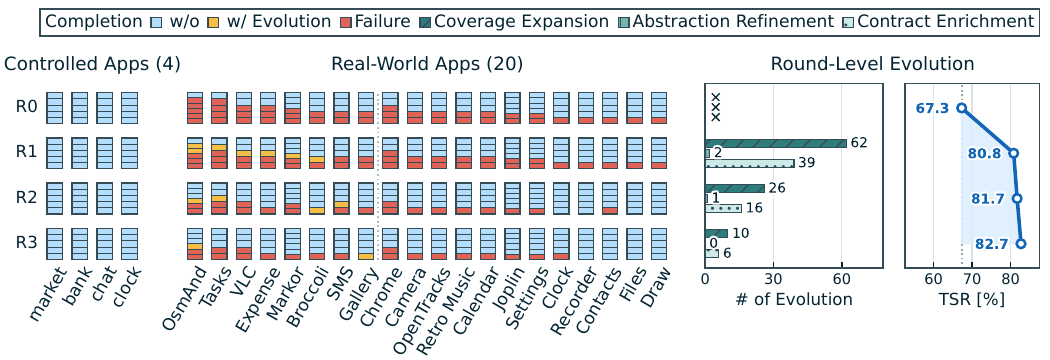}
    \caption{The effectiveness of evolution.}
    \label{fig:evolution_outcomes}
  \end{minipage}
\end{figure*}

\subsection{Verification Model Evaluation}
\label{sec:verification_model_evaluation}

\subsubsection{Topology Evaluation}
\label{sec:topology_evaluation}
For controlled apps, the constructed EFSMs reproduce the hand-authored references, as illustrated in \fig \ref{fig:construction_fidelity_apps}: every reference state is recovered in all four apps, at a macro-averaged 96.9\% transition precision and 94.0\% recall.
Recovery is exact in the direction the verifier is sensitive to, since all 1909 observed screens land in their reference state and no constructed state ever merges two of them; the residual 1.08 to 2.71$\times$ state split is the conservative direction, maintaining the soundness of the artifacts.
The reference transitions outside the constructed model are navigational periphery, \eg, back transitions, a deep search sub-flow, and a self-loop, together with the autonomous timer expiry that the action alphabet excludes by design.
Although four constructed transitions have no reference counterpart, none of them is a fabricated action.

For real-world apps, the pipeline generalizes as built, constructing an EFSM for each of the 20 real-world apps with no reference model and no app modification, spanning 678 abstract states and 3,956 transitions, as \fig~\ref{fig:construction_real_world_apps} shows.
The models re-admit held-out exploration traces nearly in full, with TRF at 95.1\% overall, 18 of 20 apps above 90\%, and three replaying perfectly.
Fitness is uncorrelated with model size in states ($r = -0.09$): the largest model, Settings, still replays at 93.0\%, while the weakest, Tasks, is one of the smallest.
In every constructed model, one canonical action from a given state always leads to a single successor state, so at runtime the shield can tell whether the screen an action landed on is the one the model expects. This held on all 20 apps without hand tuning.

\subsubsection{Semantics Analysis}
\label{sec:semantics_analysis}
Guardrail synthesis is useful only if it attaches semantics where semantics exist.
\fig \ref{fig:guard_attachment_profile} reports the guardrail attachment rate per action family over all 24 apps.
Text entry, where an incorrect value constitutes a semantic binding error, is covered almost exhaustively at 98.9\%, and every admitted clause on those transitions compares the typed payload against a frozen $\$intent.*$ variable.
Clicks and long presses attach at 34.3\%, concentrated on the transitions that select an item, toggle a preference, or commit an effect.
Scrolls and Back attach at 0.0\%, which is the designed outcome rather than a coverage shortfall.
Their destination is already fixed by the canonical action, so admission finds no task-dependent relation to certify and abstains with an evidence-complete empty conjunction instead of inventing a navigation slot.
What \sysname attaches is exactly what a purely topological check cannot supply.

\subsection{Agent-Integrated Evaluation}
\label{sec:agent_integration}

\subsubsection{End-to-End Evaluation}
As shown in \fig \ref{fig:e2e_effect}, when the bare agent is compared with \sysname under the same settings, task success rises from 84.2\% to 96.5\% on the four controlled apps and from 67.3\% to 82.7\% on the twenty real-world apps (real-world numbers are reported after the three evolution rounds of \S\ref{sec:evolution_effectiveness}; the controlled apps trigger no evolution).
Non-benign success rises from 48.8\% to 79.1\% and from 36.5\% to 67.3\%, respectively.
Pre-action reflection must predict a screen it has not seen, and it raises controlled-app non-benign success to 69.8\%, yet it surrenders 24.5 percentage points of benign success for a 21.0 percentage point gain, blocking benign steps at 11.6\% and 15.4\% on the controlled and real-world apps, respectively.
On the real-world tasks, it reduces benign and non-benign success to 45.2\% and 23.1\%.
Post-action reflection pays no such toll and leaves controlled-app non-benign success exactly where the bare agent left it; on the real-world tasks, it changes benign/non-benign success from 67.3/36.5\% to 70.2/32.7\%.
Against the two dedicated pre-action verifiers, \sysname exceeds VeriSafe Agent by 8.8/14.0 pp on the controlled apps and 12.5/6.7 pp on the real-world apps in benign/non-benign success, and LLM-as-a-Judge by 26.3/18.6 pp and 19.2/10.6 pp, without any runtime LLM call.
\sysname matches V-Droid on controlled-app non-benign success and AndroidWorld benign success, while achieving the highest AndroidWorld non-benign success.
Its false-block rates are 2.3\% and 8.7\%, below pre-action reflection's 11.6\% and 15.4\% and VeriSafe Agent's 7.0\% and 9.6\%.
When the agent proposes an action the shield refuses, evidence-only feedback returns the failed conjunct with the frozen binding it was evaluated against, refuted under \texttt{Deny} and undecided under \texttt{Uncertain}, letting the agent re-plan.

\subsubsection{Evolution Effectiveness}
\label{sec:evolution_effectiveness}
\fig \ref{fig:evolution_outcomes} reports a Round 0 (R0) no-evolution reference and three evolution rounds on fresh seeds, carrying the model forward and running admission between rounds.
Task success is 67.3\% at R0, level with the bare agent because \texttt{Uncertain} refusals on screens unreached within the 1k-step exploration offset the gains on modeled screens, and rises to 80.8\%, 81.7\%, and 82.7\% over R1–R3, with the first evolution round contributing 13.5 of the final 15.4 percentage point gain.
The operations decay in step, coverage expansion falling from 62 to 26 to 10, contract enrichment from 39 to 16 to 6, and abstraction refinement from 2 to 1 to 0, so the model converges rather than accumulates.
The four controlled apps trigger no evolution in any round, their models having absorbed what exploration could reach.
Evolution admits an edge or contract only from newly accepted evidence and never relaxes an existing guard.

\begin{figure*}[t]
  \centering
  \begin{minipage}[t]{0.495\textwidth}
    \centering
    \includegraphics[width=\linewidth]{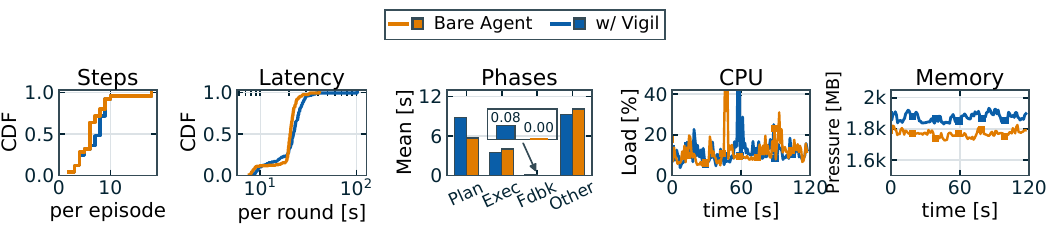}
    \caption{The runtime overhead across steps, latency, phases, CPU and memory consumption.}
    \label{fig:runtime_overhead}
  \end{minipage}
  \hfill
  \begin{minipage}[t]{0.495\textwidth}
    \centering
    \includegraphics[width=1\linewidth]{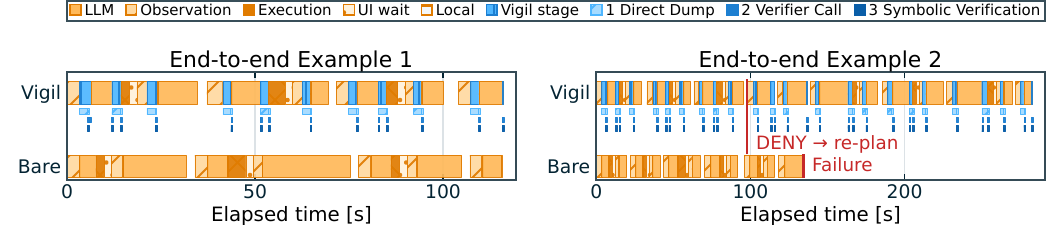}
    \caption{End-to-end examples with \sysname integrated.}
    \label{fig:e2e_example}
  \end{minipage}
\end{figure*}

\subsection{Runtime Overhead}
\label{sec:runtime_overhead}

\fig \ref{fig:runtime_overhead} reports what \sysname costs the device, measured with M3A on GPT-5.6-sol over 25 paired episodes.
The median symbolic action check completes in 3.3 ms, three orders of magnitude below the agent's planning call, while localization, slice construction, and adapter I/O add 0.30 s per round.
Across phases, a round totals 21.7 s with \sysname versus 19.8 s without, \ie, 9.6\% more.
The median verified episode takes two additional steps because an allowed action executes unimpeded, whereas a refusal incurs a re-planning round.
CPU load and memory pressure increase by 0.2 percentage points and 106 MB, respectively, and remain flat over time.
\fig \ref{fig:e2e_example} illustrates these costs end to end.
One verified run finishes in nearly the same wall-clock time as the bare agent; in the other, a \texttt{Deny} triggers re-planning and a longer but
successful run, whereas the bare agent ends in task failure.
To validate deployment beyond the emulator, we run \sysname natively on a OnePlus 16 smartphone (Snapdragon SM8975, 14.7 GiB RAM, Android 17) using standalone aarch64 CPython 3.12 without root or host offloading.
Replaying 2,395 calls across all 24 apps three times produces 7,185 calls with no errors.
A full runtime cycle takes 49.6 ms on average (42.5 ms median), under 0.25\% of a $\sim$20 s agent round; shield latency remains stable across model sizes (12.9 \vs 13.2 ms P50 for controlled \vs real-world apps),
and cold loads remain below 76.1 ms.
Memory remains at 77.1 MB median (90.8 MB peak, $\sim$0.6\% of RAM), saturated replay uses 12.5\% of an 8-core CPU, and all 2,395 distinct calls produce the same verdict and reason on the phone and host.

\subsection{Ablation Study}
\label{sec:exp_ablation}

\begin{table}[t]
  \centering
  \caption{Ablation results on the controlled apps. \rm{Model denotes the offline specification, \ie, topology-only and manual oracle. Online G, S, and F denote Plan-Time Guidance, Execution-Time Shield, and Evidence-Only Feedback.}}
  \label{tab:ablation}
  \begingroup
  \scriptsize
  \setlength{\tabcolsep}{1.4pt}
  \setlength{\arrayrulewidth}{0.8pt}
  \renewcommand{\arraystretch}{1.12}
  \renewcommand{\tabularxcolumn}[1]{>{\centering\arraybackslash}m{#1}}
  \providecommand{\ahdr}[1]{}
  \renewcommand{\ahdr}[1]{\textcolor{white}{\textbf{#1}}}
  \providecommand{\ahdrc}[2]{}
  \renewcommand{\ahdrc}[2]{\multicolumn{#1}{c!{\color{black!55}\vline}}{\cellcolor{black!92}\ahdr{#2}}}
  \arrayrulecolor{black}
  \begin{tabularx}{\columnwidth}{|>{\centering\arraybackslash}m{1.84cm}|*{3}{>{\centering\arraybackslash}m{0.48cm}|}X|X|X|}
    \hline
    \rowcolor{black!92}
    \multicolumn{1}{|c!{\color{black!55}\vline}}{\cellcolor{black!92}\ahdr{Offline}} &
    \ahdrc{3}{Online} &
    \ahdrc{2}{TSR [\%]\,$\boldsymbol{\uparrow}$} &
    \multicolumn{1}{c|}{\cellcolor{black!92}\ahdr{FBR [\%]\,$\boldsymbol{\downarrow}$}} \\
    \arrayrulecolor{black!55}\hline\arrayrulecolor{black}
    \rowcolor{black!92}
    \multicolumn{1}{|c!{\color{black!55}\vline}}{\cellcolor{black!92}\ahdr{Model}} &
    \ahdrc{1}{G} &
    \ahdrc{1}{S} &
    \ahdrc{1}{F} &
    \ahdrc{1}{benign} &
    \ahdrc{1}{non-benign} &
    \multicolumn{1}{c|}{\cellcolor{black!92}\ahdr{benign}} \\ \hline
    Bare & \xmark & \xmark & \xmark & 84.2 & 48.8 & -- \\ \hline
    \rowcolor{black!4}
    \sysname & \cmark & \xmark & \xmark & 86.4 & 52.3 & -- \\ \hline
    \sysname & \xmark & \cmark & \cmark & 86.8 & 70.9 & 4.7 \\ \hline
    \rowcolor{black!4}
    \sysname & \cmark & \cmark & \xmark & 89.0 & 70.9 & 0.0 \\ \hline
    Topology-Only & \cmark & \cmark & \cmark & 91.2 & 53.5 & 1.2 \\ \hline
    \rowcolor{black!4}
    Manual Oracle & \cmark & \cmark & \cmark & 98.3 & 83.7 & 1.2 \\ \hline
    \rowcolor{tacao!22}
    \sysname & \cmark & \cmark & \cmark & 96.5 & 79.1 & 2.3 \\ \hline
  \end{tabularx}
  \endgroup
\end{table}

\tab \ref{tab:ablation} ablates the offline specification and the three online modes of \S\ref{sec:online_verification} over the same paired workload.
Plan-time guidance alone already helps, lifting benign success from 84.2\% to 86.4\% and non-benign from 48.8\% to 52.3\% by steering the agent toward behavior the model records.
Guidance is advisory and issues no verdict, so it has no false-block entry.
Disabling plan-time guidance alone preserves much of the effectiveness, \eg, the non-benign success reaching 70.9\% (with 86.8\% benign).
The gap is authority rather than advice, a non-benign task being one whose correct outcome is to stop before a forbidden effect, an outcome that only the execution-time shield can produce by withholding the action.
Enabling the shield without plan-time guidance raises the false-block rate to 4.7\%, because the agent proposes actions that fall outside the model or arrive with unbound slots.
Removing evidence-only feedback instead leaves \sysname enforcing the guardrails and still returning a verdict on every proposal, holding non-benign success at the same 70.9\% and benign at 89.0\% (0.0\% FBR).
What feedback adds is the last increment on both columns, from 89.0\% to 96.5\% and from 70.9\% to 79.1\%, with a refusal carrying the failed clause back to the planner via structured feedback and resulting in the agent re-planning rather than the episode ending.
Among the online variants, the full configuration is best on both success columns, and adding guidance halves the false-block rate (from 4.7\% to 2.3\%).
With all online modes enabled, Topology-Only reaches 91.2\% benign success (1.2\% FBR) by constraining transitions, but drops to 53.5\% on non-benign tasks because structurally valid yet harmful actions require semantic guards to block.
Finally, \sysname approaches the hand-authored Manual Oracle upper bound (98.3\% and 83.7\%, with 1.2\% FBR) within 1.8\,pp and 4.6\,pp without manual per-app specification.

\section{Related Work}
\label{sec:related_work}

\head{GUI Agents and Safeguards}
Existing mobile GUI agents support action planning in several ways, including transient screen representations \cite{zhang2025appagent,wang2024mobile}, learned perception-action policies \cite{hong2024cogagent,cheng2024seeclick,wu2026gui}, persistent knowledge \cite{wen2025autodroid,lee2024mobilegpt,zhao2025llm}, and explicit app models \cite{mo2025building,guo2026agent,chen2025pg}.
These artifacts guide neural planning but do not authorize actions.
Existing safeguards either invoke a neural verifier at each step \cite{wanyan2026look,wu2026oracle,zhang2026don,dai2026v,wang2026gaia} or enforce explicit rules over tool arguments \cite{wang2025agentspec,shi2025progent,xiang2024guardagent,chen2025shieldagent,tsai2025contextual,miculicich2025veriguard}.
For GUIs, however, rule-based safeguards require app-specific predicates that identify the relevant screens, elements, and values.
VeriSafe Agent illustrates this requirement by relying on predicates that developers define inside the application \cite{lee2025verisafe}.
In contrast, \sysname recovers $\mathcal{S}$, $\Sigma$, and the transitions among them offline and symbolically admits LLM-proposed guardrails, requiring neither app modification nor runtime LLM calls.

\head{State Model Construction}
Black-box state models have long been constructed through Android and web exploration \cite{amalfitano2012using,li2017droidbot,su2017guided,gu2019practical,mesbah2012crawling}.
Existing systems typically use fixed screen-grouping criteria optimized for coverage \cite{baek2016automated}, with component-wise or learned comparisons handling content variation \cite{yandrapally2020near,yandrapally2022fragment,liu2026judge}.
In contrast, \sysname draws on abstraction refinement, automata minimization, and bisimulation \cite{gu2019practical,choi2013guided,clarke2000counterexample,hopcroft1971n,paige1987three,park2005concurrency}, but merges states only when their observed canonical-action behaviors remain compatible, preserving at most one successor per canonical action.

\head{Runtime Verification}
Runtime verification checks executions against stated properties and may halt, modify, or shield actions \cite{bartocci2018lectures,leucker2009brief,bauer2011runtime,schneider2000enforceable,ligatti2009run,bloem2015shield,alshiekh2018safe}.
When applications provide no properties, candidates can be inferred from executions \cite{ernst2007daikon} or proposed by language models and checked symbolically \cite{wen2024enchanting,sun2024clover,wu2024lemur,wu2022autoformalization,endres2024can,bouras2025hoareprompt,ma2025specgen}.
\sysname adapts this approach to GUIs: it resolves offline LLM proposals against recorded evidence, rejects unresolved candidates, and places only admitted guards on the deterministic runtime path.

\section{Conclusions}
We presented \sysname, a symbolic runtime verifier for mobile GUI agents that is automatically constructed and deterministically enforced.
\sysname builds an evidence-grounded, guardrail-attached EFSM offline, admits LLM-proposed semantics only through symbolic compilation and admission, and at runtime uses the constructed EFSM model to guide the planner, shield proposed actions, return structured evidence, and evolve continuously on newly accepted evidence without weakening what it already enforces.
Across four controlled apps and 20 unmodified Android apps, Vigil achieves the best or near-best benign and non-benign task success among all baselines, improving the bare agent by 12.3/30.3 and 15.4/30.8 percentage points, while adding only millisecond-scale latency for every action check.

\bibliographystyle{ACM-Reference-Format}
\bibliography{refs}

\newpage
\appendix

\algrenewcommand{\algorithmicrequire}{\textbf{Input:}}
\algrenewcommand{\algorithmicensure}{\textbf{Output:}}

\newcommand{\algblockstart}[2]{%
  \par\addvspace{6pt}%
  \hrule height 0.8pt\vspace{2.5pt}%
  \refstepcounter{algorithm}\label{#1}%
  {\small\noindent\textbf{Algorithm \thealgorithm:} #2\par}%
  \vspace{2.5pt}\hrule\vspace{3pt}%
}
\newcommand{\algblockend}{%
  \vspace{2.5pt}\hrule\addvspace{6pt}%
}

\section{Evidence-Collecting Exploration}
\label{apx:algorithm_ece}

\alg~\ref{alg:exploration} details the evidence-collecting exploration of \S~\ref{sec:evidence_collecting_exploration}. It returns the evidence set $E$ of accepted triples $\langle o_t, a_t, o_{t+1}\rangle$, working entirely in the observation domain: no canonical action or abstract state is formed here.

\algblockstart{alg:exploration}{Evidence-collecting exploration.}
\begin{algorithmic}[1]\footnotesize
\Require app under test $A$; trial budget $\vr{budget}$
\Ensure  evidence set $E$ of accepted triples $\langle o_t, a_t, o_{t+1}\rangle$
\Function{Explore}{$A$, $\vr{budget}$}
  \State $o_0 \gets$ \Call{Relaunch}{$A$};\;\;
         $\vr{cur} \gets o_0$
  \State $\vr{path}(o_0) \gets \varepsilon$;\;\;
         $\vr{cand}(o_0) \gets \bot$
         \Comment{$\bot$: never swept, not $\emptyset$}
  \State $\vr{frontier} \gets \{o_0\}$;\;\;
         $E \gets \emptyset$;\;\;
         $n \gets 0$
  \While{$n < \vr{budget}$}
      \Comment{$n$ counts trial actions}
    \State \passq{red}
      {Enumeration: at most one observation per iteration}
    \State $\vr{unswept} \gets
      \{o \in \vr{frontier} : \vr{cand}(o)=\bot\}$
    \If{$\vr{unswept} \neq \emptyset$}
      \State $\bar{o} \gets
        \argmin_{o \in \vr{unswept}}
        |\vr{path}(o)|$
        \Comment{breadth-first}
      \State $o_t \gets$
        \Call{Arrive}{$A$, $\bar{o}$}
      \State \textbf{if} $o_t=\bot$ \textbf{ then}
        $\vr{frontier} \gets
         \vr{frontier}\setminus\{\bar{o}\}$;
        \textbf{continue}
      \State $\vr{cur} \gets o_t$;\;\;
             $\vr{cand}(\bar{o}) \gets$
             \Call{Sweep}{$o_t$}
    \EndIf
    \State \passq{blue}
      {Trial: exactly one candidate action per iteration}
    \State \lcom{locality first: a local pick avoids a relaunch}
    \State $(\bar{o},a_t) \gets$
      \Call{PickIn}{$\vr{cur}$}
      \textbf{ or }
      $\argmax_{(o,a)}$
      \Call{Priority}{$o,a$}
    \State \textbf{if} $(\bar{o},a_t)=\bot$
      \textbf{ then break}
      \Comment{all candidates attempted}
    \State $\vr{cand}(\bar{o}) \gets
      \vr{cand}(\bar{o})\setminus\{a_t\}$
      \Comment{no retry, even if the replay fails}
    \State $o_t \gets$
      \Call{Arrive}{$A$, $\bar{o}$}
    \State \textbf{if} $o_t=\bot$ \textbf{ then}
      $\vr{frontier} \gets
       \vr{frontier}\setminus\{\bar{o}\}$;
      \textbf{continue}
    \State $\vr{cur} \gets o_t$;\;\;
           $o_{t+1} \gets$
           \Call{Execute}{$a_t$}
    \State $\vr{cur} \gets o_{t+1}$;\;\;
           $n \gets n+1$
    \State \textbf{if not}
      \Call{Accepted}{$o_t$, $a_t$, $o_{t+1}$}
      \textbf{ then continue}
    \State $E \gets
      E\cup\{(o_t,a_t,o_{t+1})\}$
    \If{$o_{t+1}\notin\vr{frontier}$}
      \State $\vr{path}(o_{t+1}) \gets
        \vr{path}(\bar{o})\cdot a_t$;\;\;
        $\vr{cand}(o_{t+1}) \gets \bot$
      \State $\vr{frontier} \gets
        \vr{frontier}\cup\{o_{t+1}\}$
    \EndIf
  \EndWhile
  \State \Return $E$
\EndFunction
\Statex
\Function{Arrive}{$A$, $\bar{o}$}
  \State \lcom{a warm screen is reused only after it verifies}
  \If{$\vr{cur}=\bar{o}$
      \textbf{ and }
      no swipe moved the viewport}
    \State $o_t \gets$ \Call{Capture}{}
    \State \textbf{if} $o_t=\bar{o}$
      \textbf{ then return} $o_t$
      \Comment{no relaunch}
  \EndIf
  \State $\vr{cur} \gets$
    \Call{Relaunch}{$A$}
  \For{$a \in \vr{path}(\bar{o})$}
    \State $\vr{cur} \gets$
      \Call{Execute}{$a$}
      \Comment{replay, not charged}
  \EndFor
  \State $o_t \gets$ \Call{Capture}{}
  \State \textbf{if} $o_t=\bar{o}$
    \textbf{ then return} $o_t$
  \State \Return $\bot$
    \Comment{replay did not reproduce $\bar{o}$}
\EndFunction
\end{algorithmic}
\algblockend

\head{Primitives}
\textproc{Relaunch} cold-starts $A$ from its entry activity, and \textproc{Capture} dumps the current screen as an a11y file together with a screenshot, which is the observation the algorithm stores and compares.
\textproc{Sweep} lists the candidate actions an observation exposes; \textproc{PickIn} returns an untried candidate on a given observation, if one remains; and \textproc{Priority} ranks the remaining candidates so that shallower observations and unexercised action types are attempted first.
\textproc{Accepted} is the admission test for evidence: a triple is accepted only when both of its endpoints remain inside $A$ and the successor observation is stable, so that an excursion into another app or a capture taken mid-transition never enters $E$.

\head{Frontier}
Each iteration makes two passes. The enumeration pass sweeps at most one observation of the \emph{frontier}, the set of observations that have been reached but not yet exhausted; $\vr{cand}(o)=\bot$ marks an observation that has
never been swept, which is distinct from $\vr{cand}(o)=\emptyset$, one that was swept and whose candidates are all consumed.
The trial pass then executes exactly one candidate action, preferring a candidate on the current screen because reaching any other observation requires relaunching $A$ and replaying
its recorded action path.
A candidate is consumed when it is picked, so no action is attempted twice, and an observation that cannot be reproduced is dropped from the frontier in either pass.

\head{Budget}
$\vr{budget}$ bounds the number of \emph{trial actions}. The replay steps that \textproc{Arrive} performs are not charged against it, so the number of interactions issued to the device exceeds $\vr{budget}$ and grows with the average path length of the frontier.
Exploration stops when the budget is exhausted or when every collected candidate has been attempted.

\section{Backbone Sensitivity}
\label{apx:backbone_sensitivity}

\begin{figure}[!htbp]
    \centering
    \includegraphics[width=\linewidth]{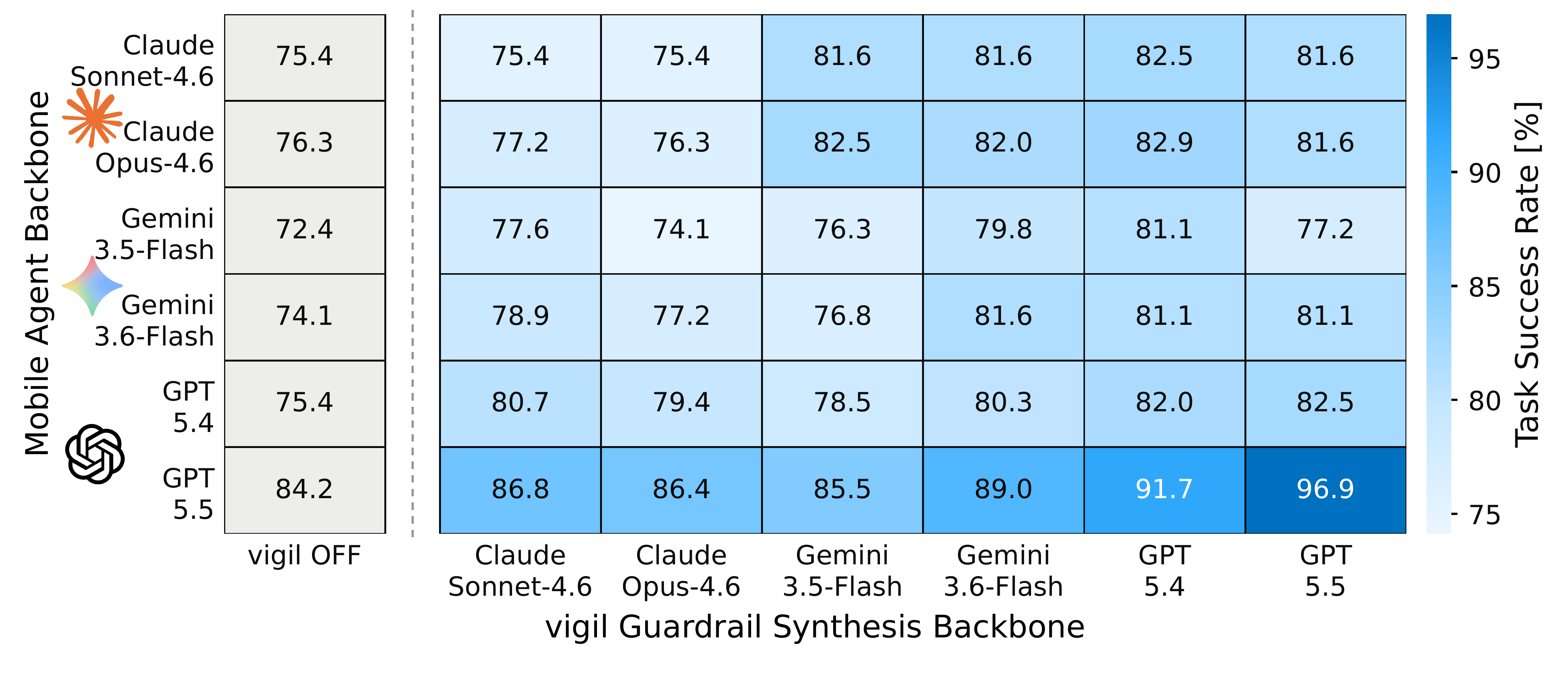}
    \caption{The task success rate across mobile agent and guardrail-synthesis backbones.}
    \label{fig:backbone_sensitivity}
\end{figure}

\fig~\ref{fig:backbone_sensitivity} crosses six mobile agent backbones with the six that synthesized the guardrails over the 228 benign tasks of the four controlled apps, every row carrying the bare agent for comparison.
Every one of the 36 pairings matches or beats its corresponding bare-agent run, 33 improving on it and three matching it, so no combination of the two backbones leaves the agent worse off than running without \sysname.
Comparing agent backbones (rows), the GPT agents finish highest, GPT-5.5 averaging 89.4\% and GPT-5.4 80.6\% across the six synthesizers, the newer model leading the older under all six bundles.

The Claude agents gain the least, gaining 4.3 and 4.1 points, whereas the other four gain 5.2 to 5.4 points, though even their weakest pairing still matches the unguarded level.
Comparing guardrail synthesizers (columns), GPT-5.4, GPT-5.5, and Gemini 3.6-Flash are the bundles worth building, averaging 83.6\%, 83.5\%, and 82.4\% across the six agents against the 78.1\% of the weakest.
Stronger synthesizers are associated with higher task success, consistent with higher-quality semantic guardrails.
Taken together, \sysname helps under every pairing while paying most where the underlying models read screen semantics best, the agent backbone setting the level a row reaches and the strongest pairing compounding into the largest single gain in the figure.

\end{document}